\documentclass[aps,showpacs,superscriptaddress]{revtex4-1}
\usepackage{graphicx}
\usepackage{subfig}
\usepackage{amsmath}
\usepackage{xcolor}
\usepackage{amsfonts}
\usepackage{color}
\usepackage{bm}
\usepackage{array}
\usepackage{amssymb}
\usepackage{dcolumn}
\usepackage{booktabs}
\usepackage{caption}
\usepackage{bbm}
\usepackage{txfonts}
\usepackage{mathtools}
\usepackage[english]{babel}
\usepackage{soul}
\usepackage[colorlinks = true,
            linkcolor = red,
            urlcolor  = magenta,
            citecolor = blue,
            anchorcolor = blue]{hyperref}

\begin{document}

\title{Momentum spectra of multiphoton electron-positron pair production in elliptically polarized weak fields}

\author{Obulkasim Olugh}
\email{Corresponding author. Email address: obulkasimolugh@163.com}
\affiliation{Department of Forensic Science and Technology, Xinjiang Police College, Urumqi 830011, China}

\date{\today}

\begin{abstract}
We investigate momentum-resolved electron-positron pair production by an elliptically polarized weak laser field in the multiphoton regime ($\gamma \gg 1$), to isolate channel by channel the intrinsic weak-field spectral features from strong-field effects in dynamically assisted two-color configurations. Using the real-time Dirac-Heisenberg-Wigner formalism, we compute two-dimensional momentum spectra for five polarizations ($\delta=0$--$1$) and frequency ratios $b=9$--$20$, covering the five- to two-photon regimes (with $b=9$ in the five-photon regime and the four-, three- and two-photon thresholds at $b \approx 10$, $13.3$ and $20$). The spectra are dominated by rings and arcs whose radii follow $p_n \approx \sqrt{(nb\omega/2)^2 - m^{*2}}$ and are nearly independent of ellipticity; increasing ellipticity redistributes the intensity from the $\pm q_x$ axis toward the $\pm q_y$ axis and transforms the low-momentum threshold structures from two longitudinal peaks, through a three-part pattern, into an annular remnant. The yield rises in steps of two to three orders of magnitude at the thresholds $b \approx 10, 13.3, 20$, with a strongly channel-dependent polarization effect: a channel at its closure edge decreases by about three orders of magnitude from linear to circular polarization, whereas near the two-photon threshold it stays weak. Compared with the two-color case, the multiphoton channels, threshold behavior and inner sub-ring originate in the weak field, while the strong field sets the momentum scale, resolves the sub-cycle $b-1$ peaks, and sustains the outer ring at threshold; the two-color yield jumps by about five orders of magnitude once the one-photon channel opens at $b\omega = 2m$. The smooth, sub-peak-free single-field rings are attributed to the insufficient vector-potential scale ($|\mathbf{A}| \lesssim 0.04\,m$) for time-to-momentum mapping.
\end{abstract}

\maketitle

\section{Introduction}

The Sauter-Schwinger effect---the nonperturbative production of electron-positron pairs from the QED vacuum in a strong electric field---is one of the oldest predictions of quantum electrodynamics \cite{Sauter1931, Heisenberg1936, Schwinger1951}. The production rate is exponentially suppressed below the critical field $E_{\text{cr}} = m_e^2 c^3 / e\hbar \approx 1.3\times10^{16}\ \text{V/cm}$, and the effect has not yet been observed directly. Nevertheless, ultrahigh-intensity laser facilities such as the Extreme Light Infrastructure (ELI) and the Station of Extreme Light (SEL) are bringing this regime within experimental reach \cite{Heinzl2009, Pike2014, Ringwald2001}, and pair production in various field configurations has accordingly received extensive theoretical attention \cite{Fedotov2023}.
Beyond conventional QED settings, the Schwinger pair-production mechanism has also been explored within holographic gravity-duality frameworks, where vacuum instability is mapped to string dynamics in bulk geometries \cite{Tahery2026}.

The applicable physical regime is governed by the Keldysh parameter $\gamma = m\omega / eE$ \cite{Keldysh1965}, with $E$ and $\omega$ the field strength and frequency: the tunneling regime for $\gamma \ll 1$, and the multiphoton absorption regime for $\gamma \gg 1$. A third scenario, the dynamically assisted Schwinger mechanism (DASM), combines a strong low-frequency field with a weak high-frequency field and enhances the production rate by many orders of magnitude \cite{Schutzhold2008, Otto2015, Torgrimsson2018}. In our earlier study of polarization-resolved DASM pair production \cite{Olugh2020}, we uncovered a striking contrast between the two regimes: for a single strong field in the tunneling regime, the interference pattern in the momentum spectrum fades out as polarization turns from linear to circular, whereas in the two-color assisted configuration the spectrum develops pronounced multiple-peak and shell structures with increasing ellipticity. Most notably, for circular polarization the ring-shaped spectrum develops $b-1$ sub-peaks along the ring, and an extra resonant peak emerges at the two-photon threshold in association with an inner sub-ring.

Those two-color results raise a natural question that cannot be answered from the combined field alone: which of the observed spectral features are intrinsic to the weak-field multiphoton process, and which are induced by the strong low-frequency field? Since both fields act simultaneously in the two-color setup, their individual contributions to the spectral morphology remain entangled. The momentum spectrum encodes far richer dynamical information than the integrated number density---it reflects the open multiphoton channels, the phase accumulation between different production pathways, and the threshold behavior of the process \cite{Hebenstreit2009, Dumlu2011}---but most existing studies of multiphoton pair production have focused on linear and circular polarization as two separate limits \cite{Krajewska2012, Wollert2015}, and investigations of elliptical polarization have been mostly restricted to the total production rate \cite{Li2015}. A momentum-resolved study that uses the \emph{identical} single weak field of the two-color setup, so as to cleanly separate the weak-field from the strong-field contributions across the full ellipticity range and multiple multiphoton thresholds, has so far been lacking.

In this work, we close this gap with three specific advances. First, we present a systematic momentum-resolved study of a single elliptically polarized weak field, covering the full ellipticity range $\delta = 0, 0.1, 0.5, 0.9, 1$ and six frequency ratios $b = 9, 10, 11, 15, 18, 20$ that span the five-photon to the two-photon regimes (with the four-, three- and two-photon thresholds at $b \approx 10$, $13.3$ and $20$). Second, and most importantly, by choosing all field parameters identical to the weak component of the two-color setup in Ref.~\cite{Olugh2020}, we separate, channel by channel, the multiphoton skeleton intrinsic to the weak field from the effects induced by the strong field, and we show quantitatively that the multiphoton channels, threshold steps and inner sub-ring are weak-field properties, whereas the momentum scale, the $b-1$ sub-peaks and the persistence of the outer ring are strong-field effects. Third, we demonstrate that the universally smooth single-field rings are not a numerical artifact but a robust physical consequence of two facts: the weak-field vector potential is too small to map distinct production times onto separable final momenta, and for circular polarization the field magnitude is constant under the envelope, so no sub-cycle timing structure exists at all. This resolves the apparent discrepancy between the smooth single-field rings and the multi-peak two-color rings reported in Ref.~\cite{Olugh2020}.

The paper is organized as follows. Section~\ref{sec:model} describes the field configuration and the DHW formalism. Section~\ref{sec:results} presents the momentum spectra for the five polarization states. Section~\ref{sec:discussion} discusses the underlying physical mechanisms and compares the multiphoton regime with the tunneling and two-color regimes. Section~\ref{sec:conclusion} summarizes the conclusions.

\section{Theoretical model and numerical method}\label{sec:model}
\subsection{Field configuration}
We consider an elliptically polarized electric field with a Gaussian temporal envelope, oscillating in the $x$--$y$ plane. The field takes the form
\begin{equation}
\mathbf{E}(t) = \frac{E_0}{\sqrt{1+\delta^2}}\, e^{-\frac{t^2}{2\tau^2}}
\begin{pmatrix}
\cos(b\omega t) \\
\delta \sin(b\omega t) \\
0
\end{pmatrix},
\label{eq:field}
\end{equation}
where $E_0$ is the reference field amplitude, $\tau$ is the pulse duration parameter of the Gaussian envelope, $\omega$ is the fundamental reference frequency, $b$ is the harmonic order, and $\delta$ is the polarization ellipticity. The parameter $|\delta| \leq 1$ spans all polarization states: $\delta=0$ corresponds to linear polarization along the $x$ axis, and $\delta=1$ to circular polarization. For $\delta=1$, the instantaneous magnitude $|\mathbf{E}(t)|$ is constant under the Gaussian envelope---a property that plays an important role in the angular structure of the spectra, as discussed in Sec.~\ref{sec:smooth}.

We operate in the weak-field multiphoton regime. The Keldysh adiabaticity parameter for the oscillating field is defined as $\gamma = m b\omega/(eE)$, where $E = E_0/\sqrt{1+\delta^2}$ is the peak field strength. For our reference parameters $E_0 = 0.01\sqrt{2}\,E_{\text{cr}}$ and $\omega = 0.05\,m$, one finds $\gamma \approx (3.5\text{--}5)\,b$, which ranges from roughly 30 to 100 for $b=9$--$20$. This places the process firmly in the multiphoton regime, where pair production proceeds via absorption of $n$ photons of frequency $b\omega$ satisfying $n\,b\omega \geq 2m$. Natural units with $\hbar = c = 1$ are used throughout, and the electron mass $m$ serves as the unit of mass, momentum, and energy.

The field parameters $E_0 = 0.01\sqrt{2}\,E_{\text{cr}}$, $\omega = 0.05\,m$ and $\tau = 100\,m^{-1}$ are chosen identical to those of the weak high-frequency component of the two-color field in Ref.~\cite{Olugh2020}, enabling a direct, field-by-field comparison with the two-color momentum spectra and number densities. The harmonic order $b$ ranges from 9 to 20, corresponding to $b\omega$ from $0.45\,m$ to $1.0\,m$, which covers the five-photon ($n=5$) to two-photon ($n=2$) regimes (the four-, three- and two-photon thresholds at $b \approx 10$, $13.3$ and $20$). Five representative polarization states are considered: $\delta = 0$ (linear), $0.1$ (near-linear), $0.5$ (intermediate), $0.9$ (near-circular), and $1$ (circular).

We emphasize that the normalization in Eq.~\eqref{eq:field}, $E = E_0/\sqrt{1+\delta^2}$, is a deliberate convention in which the total energy density of the field is held fixed as the ellipticity is varied, so that the peak field strength decreases by a factor $\sqrt{2}$ from linear ($\delta=0$) to circular ($\delta=1$) polarization. This factor is far too small to account for the multi-order-of-magnitude changes in the yield reported below: in the weak-field regime the total yield of the dominant $n$-photon channel scales as $W \propto E^{2n}$, so the $\sqrt{2}$ reduction of $E$ contributes at most a factor $2^{-n}\simeq 1/16$ (about one order of magnitude for the dominant $n=4$ channel at $b=10$), whereas the observed decrease is governed by the polarization itself, through the closure of the near-threshold channel. The polarization dependence discussed throughout this paper is therefore a genuine polarization effect and not an artifact of the field normalization.

For completeness we also state the two-color field of Ref.~\cite{Olugh2020} used in the comparison of Sec.~\ref{sec:threshold} and Fig.~\ref{fig:number_density}: it superposes a strong low-frequency component $E_1(t) = E_{1s}\,e^{-t^2/(2\tau^2)}\cos(\omega t)$ with $E_{1s}=0.1\sqrt{2}\,E_{\text{cr}}$ and the weak high-frequency component $E_2(t)$ of Eq.~\eqref{eq:field}, taken at the same ellipticity $\delta$. This explicit definition makes Fig.~\ref{fig:number_density} self-contained; the two-color and tunneling results quoted there are taken from Ref.~\cite{Olugh2020} as a comparative reference and are not recomputed in the present work.

\subsection{Dirac-Heisenberg-Wigner formalism}
To describe the nonperturbative vacuum decay dynamics in time-dependent background fields, we employ the real-time Dirac-Heisenberg-Wigner (DHW) formalism. This approach provides a covariant phase-space representation of quantum fields and is particularly well suited for spatially homogeneous time-dependent backgrounds, as it naturally accounts for memory effects and spin dynamics \cite{Bialynicki1991, Hebenstreit2010, Fedotov2023, Kohlfurst2019}. The same numerical framework was used in our earlier two-color study \cite{Olugh2020}, ensuring full methodological consistency.

The formalism is built on the gauge-invariant two-point correlation function of Dirac field operators in the Heisenberg picture. To preserve gauge invariance in the presence of an external vector potential $A_\mu$, a Wilson line factor is inserted between the field operators:
\begin{equation}
\hat{\mathcal{C}}_{\alpha\beta}(\mathbf{r}, \mathbf{s}, t) = \mathcal{U}(A; \mathbf{r}, \mathbf{s}) \left\langle 0 \left| \left\{ \hat{\bar{\psi}}_\beta\left(\mathbf{r} - \tfrac{\mathbf{s}}{2}, t\right), \hat{\psi}_\alpha\left(\mathbf{r} + \tfrac{\mathbf{s}}{2}, t\right) \right\} \right| 0 \right\rangle,
\end{equation}
where $\mathbf{r}$ and $\mathbf{s}$ denote the center-of-mass and relative coordinates, respectively. The Wilson line factor
\begin{equation}
\mathcal{U}(A; \mathbf{r}, \mathbf{s}) = \exp\left( -ie \int_{-1/2}^{1/2} d\lambda \, \mathbf{s} \cdot \mathbf{A}(\mathbf{r} + \lambda \mathbf{s}, t) \right)
\label{eq:wilson_line}
\end{equation}
ensures the gauge invariance of the density operator.

The phase-space distribution is obtained by Fourier transforming the correlation function with respect to the relative coordinate $\mathbf{s}$, which defines the Wigner operator
\begin{equation}
\hat{\mathcal{W}}_{\alpha\beta}(\mathbf{r}, \mathbf{q}, t) = \frac{1}{2} \int d^3s \, e^{-i\mathbf{q} \cdot \mathbf{s}} \, \hat{\mathcal{C}}_{\alpha\beta}(\mathbf{r}, \mathbf{s}, t),
\end{equation}
where $\mathbf{q}$ is the canonical momentum. Its vacuum expectation value defines the Wigner function $\mathbbm{W}(\mathbf{r}, \mathbf{q}, t)$.

Projecting the $4\times4$ matrix-valued Wigner function onto the complete Clifford-algebra basis yields sixteen real-valued components:
\begin{equation}
\mathbbm{W} = \frac{1}{4} \left( \mathbbm{1} \mathbbm{S} + i\gamma_5 \mathbbm{P} + \gamma^\mu \mathbbm{V}_\mu + \gamma^\mu \gamma_5 \mathbbm{A}_\mu + \sigma^{\mu\nu} \mathbbm{T}_{\mu\nu} \right),
\end{equation}
where $\mathbbm{S}$, $\mathbbm{P}$, $\mathbbm{V}_\mu$, $\mathbbm{A}_\mu$, and $\mathbbm{T}_{\mu\nu}$ are the scalar, pseudoscalar, vector, axial-vector, and antisymmetric tensor components, respectively.

For a spatially uniform electric field polarized in the $xy$-plane, symmetry analysis of the DHW formalism \cite{Kohlfurst2015} reduces the system to a closed set of ten ordinary differential equations for the non-vanishing components. The system can be written compactly as a transport-like equation
\begin{equation}
\left( \partial_t + e \mathbf{E}(t) \cdot \nabla_{\mathbf{q}} \right) \mathbf{w}(\mathbf{q}, t) = \mathcal{H}(\mathbf{q}, t)\, \mathbf{w}(\mathbf{q}, t),
\end{equation}
where the state vector is $\mathbf{w} = (f, v_x, v_y, v_z, a_x, a_y, a_z, t_{xy}, t_{xz}, t_{yz})^T$ and $\mathcal{H}(\mathbf{q}, t)$ is a $10 \times 10$ coupling matrix that depends on the instantaneous field and the kinetic momentum $\mathbf{p}(t) = \mathbf{q} - e\mathbf{A}(t)$.

The one-particle momentum distribution function $f(\mathbf{q}, t)$ is governed by the coupled ODE system \cite{Hebenstreit2010}
\begin{align}
\dot{f} &= \frac{e\mathbf{E}(t) \cdot \mathbf{v}}{2\Omega}, \\
\dot{\mathbf{v}} &= \frac{2}{\Omega^3} \left[ (e\mathbf{E}\cdot\mathbf{p}) \mathbf{p} - e\mathbf{E} \Omega^2 \right] (f - 1) - \frac{(e\mathbf{E}\cdot\mathbf{v}) \mathbf{p}}{\Omega^2} - 2\mathbf{p} \times \mathbf{a} - 2m \mathbf{t}, \\
\dot{\mathbf{a}} &= -2\mathbf{p} \times \mathbf{v}, \\
\dot{\mathbf{t}} &= \frac{2}{m} \left[ m^2 \mathbf{v} - (\mathbf{p} \cdot \mathbf{v}) \mathbf{p} \right],
\end{align}
where $\Omega(\mathbf{q}, t) = \sqrt{m^2 + \mathbf{p}^2(t)}$ is the single-particle quasi-energy. The system is initialized in the vacuum state at $t\to-\infty$: $f(\mathbf{q}, -\infty) = 0$ and $\mathbf{v} = \mathbf{a} = \mathbf{t} = \mathbf{0}$.

After the pulse has passed, the asymptotic momentum distribution and the total number density of created pairs are given by
\begin{equation}
f(\mathbf{q}) = \lim_{t\to+\infty} f(\mathbf{q}, t), \qquad
n = \int \frac{d^3 q}{(2\pi)^3} f(\mathbf{q}, +\infty).
\end{equation}
Throughout this work $f(\mathbf{q},t)$ denotes the \emph{electron} one-particle momentum distribution; the positron distribution is $f(-\mathbf{q},t)$. The positron spectrum follows by charge conjugation together with momentum inversion; since we display the full $\pm\mathbf{q}$ plane the two species share the same plot, so the number density $n$ counts the number of created pairs (equivalently, the number of electrons or positrons). This framework has been extensively benchmarked and is known to correctly reproduce the interference patterns and threshold behavior characteristic of the multiphoton pair production regime \cite{Hebenstreit2010, Kohlfurst2015}.

\section{Momentum spectra for different polarizations}\label{sec:results}
We now present the two-dimensional momentum spectra in the $(q_x, q_y)$ plane (with $q_z=0$) for each polarization state and describe their main features. All color bars are normalized independently per panel and therefore do not share a common global scale; the colorbar maximum in each panel gives the peak yield in that panel, while cross-panel comparisons of the total yield are made using the number densities in Fig.~\ref{fig:number_density}.

\subsection{Linear and near-linear polarization ($\delta = 0$ and $0.1$)}\label{sec:lin}
\begin{figure}[ht]
\centering
\includegraphics[width=14cm]{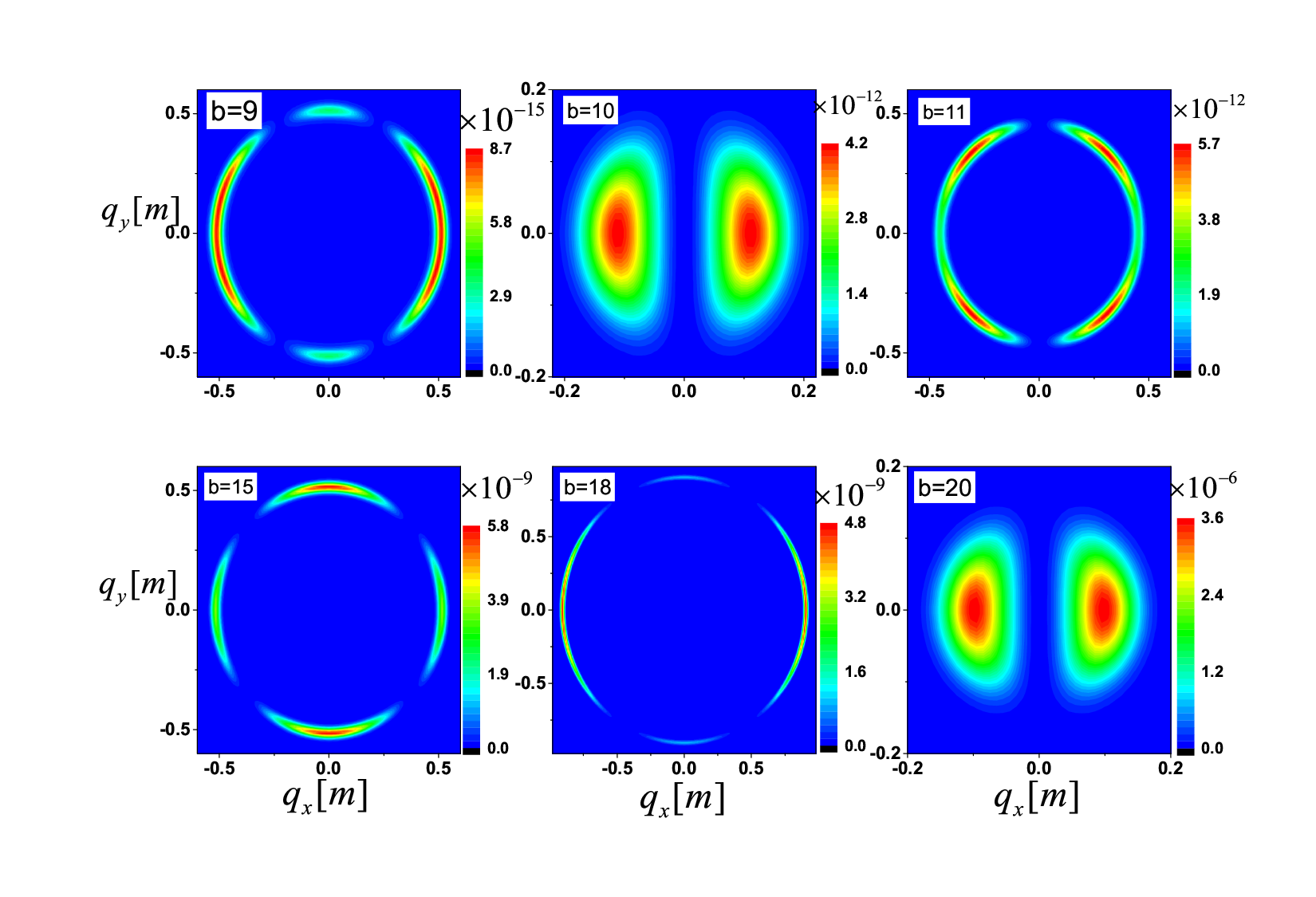}
\caption{Momentum spectra of created electron-positron pairs in the $(q_x, q_y)$ plane (with $q_z=0$) for the linearly polarized ($\delta=0$) weak field, with frequency ratios $b=9, 10, 11, 15, 18, 20$ from top left to bottom right, respectively. The field parameters are $E_0 = 0.01\sqrt{2}\, E_{\text{cr}}$, $\omega = 0.05\, m$, and $\tau = 100\, m^{-1}$. The axis range of each panel is adapted to the momentum scale of the dominant channel in order to resolve the contraction of the distribution at the multiphoton thresholds ($b=10$ and $b=20$ are shown on a reduced $[-0.2,0.2]\,m$ window, while the $b=18$ panel uses an enlarged window to accommodate the larger ring radius of its dominant channel).}
\label{fig:delta0}
\end{figure}

Figure~\ref{fig:delta0} shows the momentum spectra for linear polarization. The spectra exhibit symmetric ring-like or arc-like structures about the $q_y$ axis. For most harmonic orders ($b=9, 11, 18$) the intensity along the ring is highest on the left and right sides (large $|q_x|$) and weakest near $q_x \approx 0$, as expected when the quiver momentum imparted by the field is dominated by its $x$ component. Along the $q_x$ direction the spectrum shows discrete peaks corresponding to the different multiphoton absorption channels. The corresponding threshold jumps are quantified in Fig.~\ref{fig:number_density} and discussed in Sec.~\ref{sec:threshold}. The peak positions follow a characteristic non-monotonic evolution with $b$: near each $n$-photon threshold the peaks first shift toward the origin, since the kinetic energy of the pairs vanishes at the threshold, and move outward again as the photon energy rises further above it. This ``threshold contraction -- above-threshold expansion'' pattern repeats at each multiphoton resonance.

For $b=9$, below the four-photon threshold but above the five-photon threshold, the spectrum consists of a ring of radius about $0.5\,m$ with the brightest segments on the left and right. At $b=10$, near the four-photon threshold, the peaks contract toward the origin to $q_x \approx \pm 0.15\, m$, taking the form of vertically elongated ellipses. For $b=11$, above the threshold, the peaks move outward again and recover the ring-like shape. At $b=15$, above the three-photon threshold, the spectrum opens into a nearly closed ring of radius about $0.5\, m$, with the strongest intensity now at the top and bottom (along $\pm q_y$); at $b=18$ the ring becomes thinner and sharper, with a larger radius of about $0.9\, m$. At $b=20$, near the two-photon threshold, the spectrum contracts back to two vertically extended elliptical peaks near the origin, analogous to the $b=10$ pattern. No additional transverse interference fringes appear, consistent with the effectively one-dimensional quiver motion in a linearly polarized field.

We note that the three-photon threshold lies at $b\omega = 2m/3 \approx 0.667\,m$, i.e. $b \approx 13.3$, which is not exactly sampled by our integer frequency-ratio scan. Its threshold behavior can nevertheless be inferred from the adjacent panels: at $b=11$, the four-photon channel is open while the three-photon channel is still closed, and at $b=15$, the three-photon channel has just opened. The step-like jump of the yield at $b \approx 13.3$ is clearly visible in the number density of Fig.~\ref{fig:number_density}. The momentum spectra at $b=11$ and $b=15$ therefore bracket the three-photon threshold and exhibit the expected threshold contraction and above-threshold expansion; moreover, this contraction is fixed analytically by the channel-closing kinematics of Eq.~\eqref{eq:pn} ($nb\omega/2 \to m^*$) together with the finite pulse bandwidth, since the dressing is only a small second-order correction in this parameter regime, so that a spectrum computed exactly at $b \approx 13.3$ would only reproduce the same contraction already implied by the neighboring panels.

\begin{figure}[ht]
\centering
\includegraphics[width=14cm]{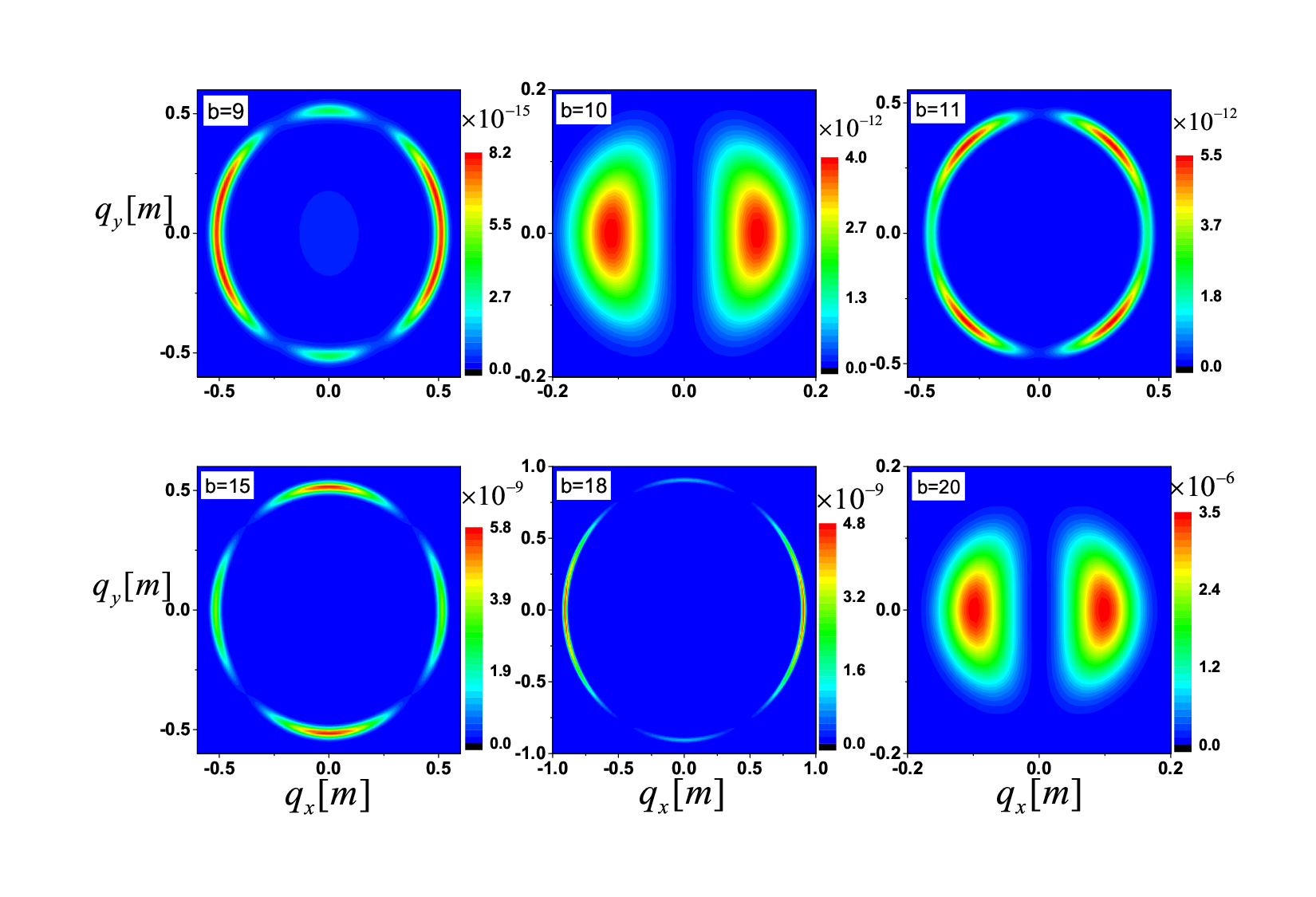}
\caption{Momentum spectra of created electron-positron pairs in the $(q_x, q_y)$ plane (with $q_z=0$) for the near-linear elliptically polarized ($\delta=0.1$) weak field, with frequency ratios $b=9, 10, 11, 15, 18, 20$ from top left to bottom right, respectively. The field parameters and window conventions are the same as in Fig.~\ref{fig:delta0}.}
\label{fig:delta01}
\end{figure}

At $\delta=0.1$ (Fig.~\ref{fig:delta01}) the overall morphology stays very close to the linear case: the ring radii, the contraction at the thresholds ($b=10, 20$), and the peak yield in each panel are essentially the same as for $\delta=0$. The gross structure is evidently governed by the dominant $x$ component of the field, with the weak transverse component acting as a perturbation that merely redistributes the intensity along and around the ring. A closer look reveals several systematic differences. First, the weak connecting branches at the top and bottom of the ring, barely visible at $\delta=0$, gain appreciable intensity, so the ring looks more closed (most clearly for $b=9$ and $b=11$). Second, a faint residual distribution appears near the origin for $b=9$. Third, the intensity around the ring becomes slightly asymmetric with respect to the $q_y$ axis, and the threshold peaks at $b=10$ and $b=20$ shift marginally toward the positive $q_y$ side. All three features come from the $y$ component of the field, which imparts transverse momentum to the pairs and opens additional production pathways; pairs created at different phases of the oscillation acquire different transverse momenta, and the resulting phase differences show up as the observed redistribution and asymmetry. At this weak ellipticity, well-resolved transverse interference fringes have not yet formed.

\subsection{Intermediate and near-circular polarization ($\delta = 0.5$ and $0.9$)}\label{sec:int}
\begin{figure}[ht]
\centering
\includegraphics[width=14cm]{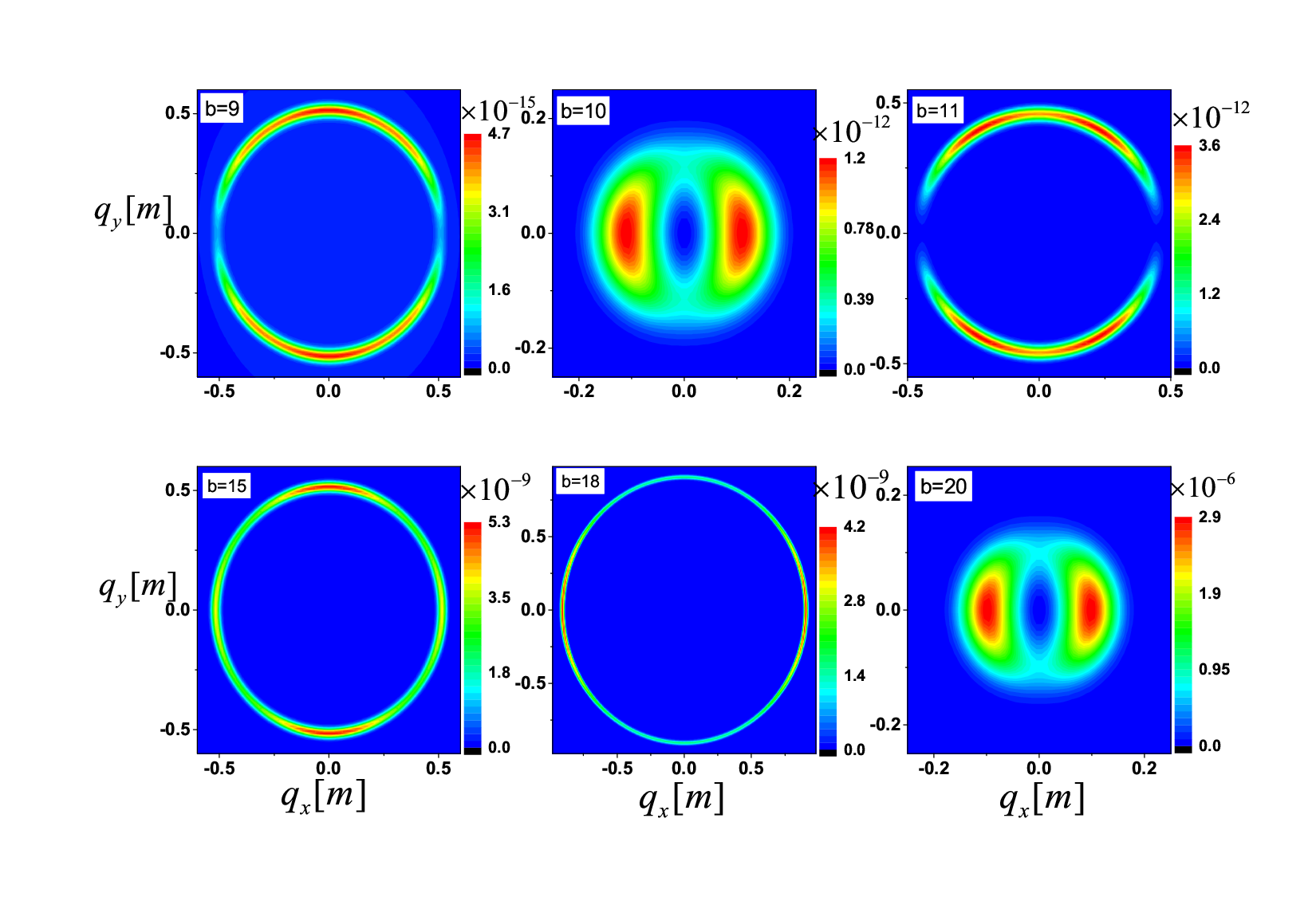}
\caption{Momentum spectra of created electron-positron pairs in the $(q_x, q_y)$ plane (with $q_z=0$) for the intermediate elliptically polarized ($\delta=0.5$) weak field, with frequency ratios $b=9, 10, 11, 15, 18, 20$ from top left to bottom right, respectively. The field parameters and window conventions are the same as in Fig.~\ref{fig:delta0}.}
\label{fig:delta05}
\end{figure}

At the intermediate ellipticity $\delta=0.5$ (Fig.~\ref{fig:delta05}), the spectra retain the ring-shaped structure and the same dominant radii as before, but the intensity along the ring is rearranged in a striking way. For $b=9$ and $b=11$ the brightest arcs now sit at the top and bottom of the ring (along $\pm q_y$), while the left and right sides are strongly weakened and, for $b=11$, partially broken---just opposite to the linear-polarization pattern. The enhanced transverse quiver momentum imparted by the $y$ component evidently catches up with the longitudinal component at this ellipticity. The $b=15$ panel shows the same top-and-bottom-dominated ring as at $\delta=0$, and the thin ring at $b=18$ is nearly unchanged.

The threshold panels $b=10$ and $b=20$ develop something new: besides the two vertically elongated peaks at $q_x \approx \pm 0.15\, m$ already present for linear polarization, a pronounced central component emerges at $q_x \approx 0$, elongated along the $q_y$ direction with a depleted core, so that the spectrum takes a three-part structure. This central component corresponds to pairs produced with small longitudinal momentum, a channel suppressed for strictly linear polarization but opened once the transverse field component participates in the multiphoton absorption. With increasing ellipticity the central structure grows in relative weight and evolves into the central remnant discussed below. In all panels the peak yield is moderately below the corresponding $\delta=0$ value (most visibly at $b=10$, where the maximum drops from about $4.2\times10^{-12}$ to $1.2\times10^{-12}$), consistent with the weak polarization dependence of the total yield in the multiphoton regime. Such ring and shell structures therefore already exist in the single weak-field multiphoton regime; they are not unique to dynamically assisted two-color fields, but follow from discrete multiphoton channels combined with the transverse acceleration by the polarized field \cite{Otto2015}.

\begin{figure}[ht]
\centering
\includegraphics[width=14cm]{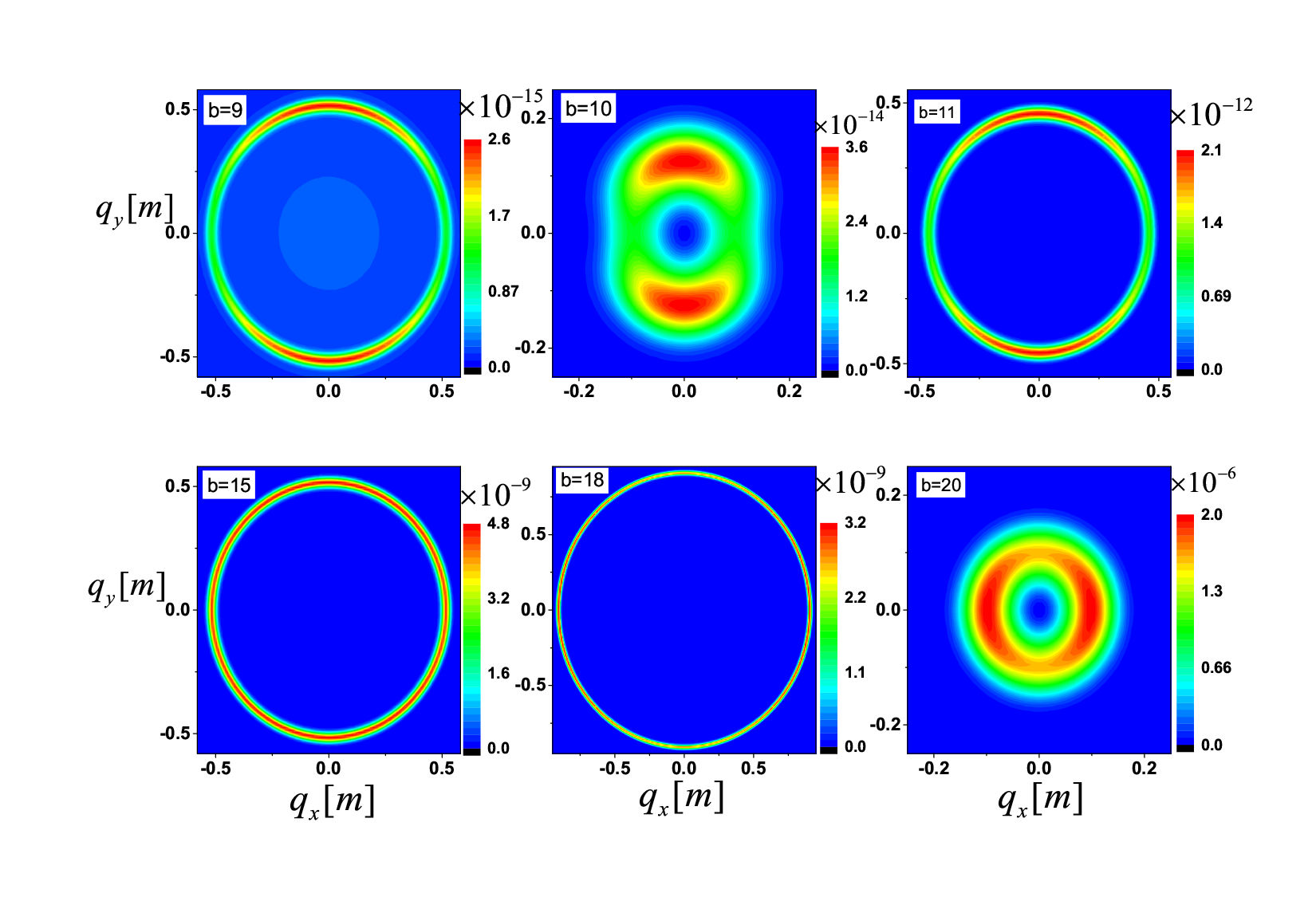}
\caption{Momentum spectra of created electron-positron pairs in the $(q_x, q_y)$ plane (with $q_z=0$) for the near-circular elliptically polarized ($\delta=0.9$) weak field, with frequency ratios $b=9, 10, 11, 15, 18, 20$ from top left to bottom right, respectively. The field parameters and window conventions are the same as in Fig.~\ref{fig:delta0}.}
\label{fig:delta09}
\end{figure}

As $\delta$ approaches 1 (Fig.~\ref{fig:delta09}), the spectrum closes into essentially complete, smooth rings with the same dominant radii as at smaller ellipticities. The intensity along the ring is highest at the top and bottom (along $\pm q_y$) for $b=9$, $b=11$ and $b=15$, continuing the trend established at $\delta=0.5$, while the thin ring at $b=18$ is nearly uniform. A classical acceleration picture would map pair creation at the successive maxima of the field magnitude onto distinct points along the ring, as indeed happens in the two-color field, where such sub-peaks are clearly resolved at comparable harmonic orders \cite{Olugh2020}. Here, however, no sub-peak structure is resolved: within the resolution of the calculation the rings are smooth, a robust property of the single weak field explained in Sec.~\ref{sec:smooth}.

The most characteristic features of the near-circular regime appear in the low-momentum structures inside the ring. For $b=9$ a faint central disc emerges at the origin. For $b=10$ the pair of longitudinal peaks seen at linear polarization is replaced by two bright horizontal arcs at $q_y \approx \pm 0.1\, m$ surrounding a small central annular structure with a depleted center. At $b=20$ the spectrum collapses onto a clearly resolved inner ring of radius $\approx 0.1\, m$ with a filled interior---the central remnant that survives, in isolated form, for circular polarization at the two-photon threshold. The sequence of threshold structures across the polarization scan, two longitudinal peaks ($\delta=0$), a three-part pattern ($\delta=0.5$), and an annular remnant ($\delta \to 1$), traces how the transverse field component progressively reshapes the low-momentum part of the spectrum.

The peak yields decrease with ellipticity in a strongly channel-dependent way: at the four-photon threshold ($b=10$) the maximum falls by about three orders of magnitude relative to $\delta=0$ as the ellipticity grows toward the circular limit (from $4.2\times10^{-12}$ at $\delta=0$, through $1.2\times10^{-12}$ at $\delta=0.5$, down to $3.5\times10^{-15}$ at $\delta=1$), whereas near the two-photon threshold ($b=20$) the reduction is only a factor of about two. The polarization dependence of the production rate is thus pronounced for the higher-order channels but weak near the two-photon threshold, in agreement with the number-density analysis of Sec.~\ref{sec:threshold}.

\subsection{Circular polarization ($\delta = 1$)}\label{sec:circ}
\begin{figure}[ht]
\centering
\includegraphics[width=14cm]{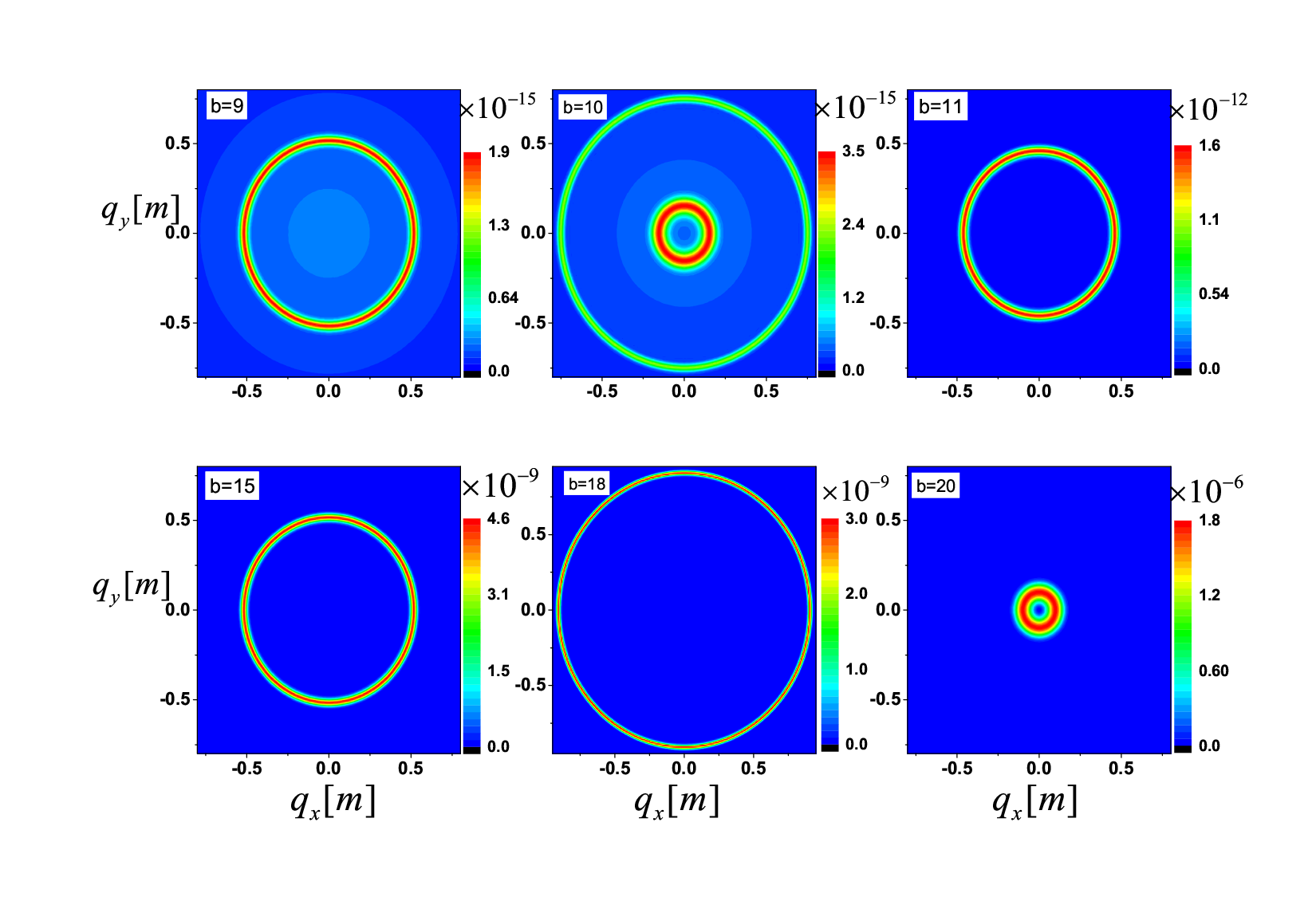}
\caption{Momentum spectra of created electron-positron pairs in the $(q_x, q_y)$ plane (with $q_z=0$) for the circularly polarized ($\delta=1$) weak field, with frequency ratios $b=9, 10, 11, 15, 18, 20$ from top left to bottom right, respectively. The field parameters are the same as in Fig.~\ref{fig:delta0}. Panels $b=9,10,11,15,18$ share the window $[-1,1]\,m$; the $b=20$ panel uses a reduced $[-0.2,0.2]\,m$ window to resolve the central remnant at the two-photon threshold.}
\label{fig:delta1}
\end{figure}

For circular polarization (Fig.~\ref{fig:delta1}), the spectra consist of perfectly circular, origin-centered rings whose radii are the same as at smaller ellipticities. This confirms that the radii are fixed by the kinematics of the dominant absorption channel,
\begin{equation}
p_n \approx \sqrt{(nb\omega/2)^2 - m^{*2}},
\label{eq:pn}
\end{equation}
with $m^*$ the effective mass (see Sec.~\ref{sec:threshold}), and not by the polarization state; the radius consequently varies non-monotonically with $b$. The panels $b=9$, $11$, $15$ and $18$ correspond to the dominant five-, four-, three- and three-photon channels, with $p_n \approx 0.5$, $0.45$, $0.5$ and $0.9\,m$, respectively, in excellent agreement with the observed radii.

Throughout this paper the dominant open channel at a given harmonic order follows from the threshold condition $n\,b\omega \geq 2m$, i.e.\ $n = \lceil 2m/(b\omega)\rceil = \lceil 40/b\rceil$ for our parameters, giving the assignment $n = 5, 4, 4, 3, 3, 2$ for $b = 9, 10, 11, 15, 18, 20$. At $b=10$ ($b\omega = 0.5\,m$) the four-photon channel sits exactly at its closure edge, and at $b=20$ ($b\omega = 1.0\,m$) the two-photon channel does likewise; both are sustained only by the finite pulse bandwidth.

As in the near-circular case the rings are smooth. This is in marked contrast to the two-color field case, where $b-1$ distinct peaks develop along the ring for circular polarization up to $b\omega = 0.95\,m$ \cite{Olugh2020}. The sub-peak structure expected for rotating fields is absent for two reasons: for $\delta=1$ the field magnitude is constant under the envelope, so there is no sub-cycle timing structure at all, and in any case the weak-field vector potential is too small to separate production events in momentum space (Sec.~\ref{sec:smooth}). A weak angular modulation survives---the rings are slightly brighter at the top and bottom---as the last remnant of the redistribution seen at intermediate ellipticities.

The angular distribution along the ring is nevertheless governed by the mapping $\mathbf{q} \approx \mathbf{A}(t_k)$ \cite{Blinne2016, Otto2015, Olugh2020}; what survives is only a nearly isotropic ring.

The clearest multi-ring structure appears at $b=10$: two concentric rings are superimposed on a faint diffuse background, an intense inner ring of radius $\approx 0.15\,m$ and a weaker outer ring of radius $\approx 0.75\,m$. The outer ring belongs to the five-photon channel ($p_5 \approx 0.75\,m$), while the inner ring is the remnant of the four-photon channel, which lies exactly at its closure edge, $p_4^2 = (4b\omega/2)^2 - m^{*2} \approx 0$ at $b\omega = 0.5\,m$, and is sustained only by the finite pulse bandwidth. This panel displays the concentric-ring structure characteristic of multiphoton pair production in a rotating field in its clearest form.

At the two-photon threshold, $b=20$ with $b\omega = 1.0\,m$, the behavior changes qualitatively: the two-photon channel satisfies $(nb\omega/2)^2 < m^{*2}$ and closes, and the dominant structure collapses onto a central remnant, a bright inner ring of radius $\approx 0.06\,m$ with a filled interior, extending down to $|\mathbf{q}|\approx 0$ thanks to the finite pulse bandwidth. The three-photon ring is pushed outward to $p_3 \approx 1.1\,m$, beyond the plotted window. The contrast with the two-color case is instructive: there the strong low-frequency field reopens and sustains the outer ring, which then overlaps the inherited inner structure at negative $q_y$ and produces the additional resonant peak \cite{Olugh2020}. In the single weak field the inner structure stands alone.

Finally, the polarization dependence of the yield is strongly channel-dependent: from $\delta=0$ to $\delta=1$ the maximum in the $b=10$ panel drops by about three orders of magnitude ($4.2\times10^{-12} \to 3.5\times10^{-15}$), the panels $b=9$ and $b=11$ weaken by factors of about four, and the remaining panels ($b=15$, $18$, $20$) only by about a factor of two. The four-photon channel, sitting exactly at its closure edge, is by far the most sensitive to the polarization state.

\section{Discussion and physical interpretation}\label{sec:discussion}

\subsection{Polarization morphology and the smoothness of the rings}\label{sec:smooth}
Taken together, the results of Sec.~\ref{sec:results} show that the polarization reshapes the spectra in a well-ordered way. For all $\delta$ the radii of the rings and arcs are set by the dominant open channel through Eq.~\eqref{eq:pn}: the radii at $b=9, 11, 15, 18$ are the same for $\delta=0$ and $\delta=1$, and only the threshold panels contract, in a polarization-independent way, when a channel closes. What the ellipticity changes is the angular distribution of the intensity along the ring: strongest along $\pm q_x$ for linear polarization, redirected toward $\pm q_y$ as $\delta$ grows, with the inversion completed already at $\delta=0.5$ for $b=9$ and $b=11$. In parallel, the low-momentum threshold structures evolve from two longitudinal peaks through the three-part pattern to the annular remnant.

The yield is where the polarization actually leaves its mark. It increases in steps of two to three orders of magnitude at the four-, three- and two-photon thresholds ($b \approx 10, 13.3, 20$), reflecting the opening of the four-, three- and two-photon channels, and the size of the polarization effect depends sharply on the channel: away from channel-closing edges the yields change only by factors of a few between $\delta=0$ and $\delta=1$, whereas the four-photon channel at $b=10$, which sits exactly at its closure edge and is sustained only by the finite pulse bandwidth, loses about three orders of magnitude from linear to circular polarization. The spectra near a channel-closing edge can therefore serve as highly sensitive probes of the finite pulse bandwidth and of the polarization state.

A natural expectation for a rotating field is that pairs are created predominantly at the local maxima of the field, and that their final momenta follow the vector potential at those instants, $\mathbf{q} \approx \mathbf{A}(t_k)$ \cite{Blinne2016, Otto2015, Olugh2020}; this would produce a number of discrete sub-peaks along the ring. Such sub-peaks were indeed observed in the two-color calculations of Ref.~\cite{Olugh2020}, where for circular polarization $b-1$ peaks appear along the ring up to $b\omega = 0.95\,m$. The single weak-field spectra of the present work do not show them: the rings are smooth for every $b$ and every $\delta$, including the circular case.

The reason lies in the scale of the time-to-momentum mapping. The magnitude of the vector potential of the weak field is $|\mathbf{A}| \sim E_0/(b\omega) \lesssim 0.04\,m$ for our parameters---more than an order of magnitude smaller than the ring radii $p_n \sim 0.5$--$0.9\,m$. Production events at different times within a cycle are therefore mapped to nearly the same point of the ring and cannot be separated; in addition, for $\delta=1$ the field magnitude is constant under the envelope, so there is no sub-cycle timing structure at all. The sub-peaks are smeared into a smooth angular distribution, and what remains visible is only the slow angular modulation discussed above.

In the two-color field the situation differs in both respects. First, the strong component provides a large mapping scale, $|\mathbf{A}_1| \sim E_{1s}/\omega \approx 2.8\,m$, so that production events separated in time are mapped to well-separated momenta. Second, the superposition of the two fields modulates the total field magnitude at the beat frequency $(b-1)\omega$, which supplies the sub-cycle timing structure with $b-1$ maxima per fundamental period \cite{Olugh2020}. Both ingredients conspire to resolve the $b-1$ peaks along the two-color ring.

The sub-peak structure is thus not an intrinsic weak-field feature but a joint effect of the two-color field: the weak field sets the harmonic order that defines the beat frequency and provides the multiphoton channel skeleton, while the superposition of the two fields generates the sub-cycle amplitude modulation, and the strong field supplies the large vector potential required for momentum-space resolution. This resolves the apparent discrepancy between the smooth single-field rings found here and the multi-peak two-color rings of Ref.~\cite{Olugh2020}, and it sharpens the interpretation given there.

\subsection{Interference and yield: multiphoton versus tunneling regime}\label{sec:interf}
The polarization dependence of the interference and of the yield in the multiphoton regime runs opposite to the tunneling regime. There, interference originates from the phase difference between pairs of turning points in the complex time plane, defined by $\Omega(\mathbf{q}, t_p) = 0$; as the polarization increases, the dominant turning points move away from the real time axis, phase coherence is lost, and the interference pattern vanishes, exactly as observed for the single strong field in Ref.~\cite{Olugh2020}. The total yield follows the same trend: the number density of the strong field alone drops by about four orders of magnitude from linear to circular polarization (see Fig.~\ref{fig:number_density}).

In the multiphoton regime the turning points lie close to the real time axis, and increasing ellipticity opens more transverse momentum channels and more production pathways with different phases \cite{Blinne2016, Dumlu2011, Li2015}. The superposition of these pathways redistributes the intensity along the ring in the manner described in Sec.~\ref{sec:smooth} instead of washing it out, and the total yield becomes nearly polarization-insensitive. The angular modulation that survives on the smooth rings is the multiphoton counterpart of the St\"uckelberg interference between production events at different times \cite{Akkermans2012}; its full resolution, however, requires the large vector potential of an additional strong field. The opposite polarization behavior of the interference pattern and of the yield is thus a clear signature separating the multiphoton from the tunneling regime.

\subsection{Threshold behavior, effective mass, and the two-color comparison}\label{sec:threshold}
The spectra show clear threshold behavior corresponding to $n$-photon processes at $b\omega \approx 2m/n$ for $n = 4, 3, 2$. A slight upward shift of the observed thresholds with respect to the naive $n\,b\omega = 2m$ condition would in principle arise from the effective-mass dressing of the charged particles in an oscillating field \cite{Kohlfurst2014, Kohlfurst2015}. For an infinitely long plane wave the effective mass is $m^* \approx m\sqrt{1+\xi^2}$ for \emph{circular} polarization and $m^* \approx m\sqrt{1+\xi^2/2}$ for \emph{linear} polarization, with $\xi = eE/(m b\omega)$; for the elliptically polarized Gaussian pulse used here these are only qualitative references, not exact results. With the parameters of this work, $\xi = eE/(mb\omega) \approx 0.28/b$ for linear ($\delta=0$) and $\approx 0.20/b$ for circular ($\delta=1$) polarization. Using the corresponding polarization factor, the induced mass shift at $b=10$ is $m^*-m \approx m\,\xi^2/4 \approx 2\times 10^{-4}\,m$ for linear and $\approx m\,\xi^2/2 \approx 2\times 10^{-4}\,m$ for circular polarization---i.e.\ a few $\times 10^{-4}\,m$ in either case, more than one order of magnitude smaller than the pulse bandwidth $\Delta\omega\sim 1/\tau = 10^{-2}\,m$. This effective-mass estimate is best read as a consistency check rather than a rigorous validation: it is derived for monochromatic plane-wave backgrounds in the long-pulse limit and does not explicitly incorporate the polarization parameter. The effective-mass shift is therefore a small correction; the near-threshold structure is governed by the finite pulse bandwidth.

\begin{figure}[ht]
\centering
\includegraphics[width=11cm]{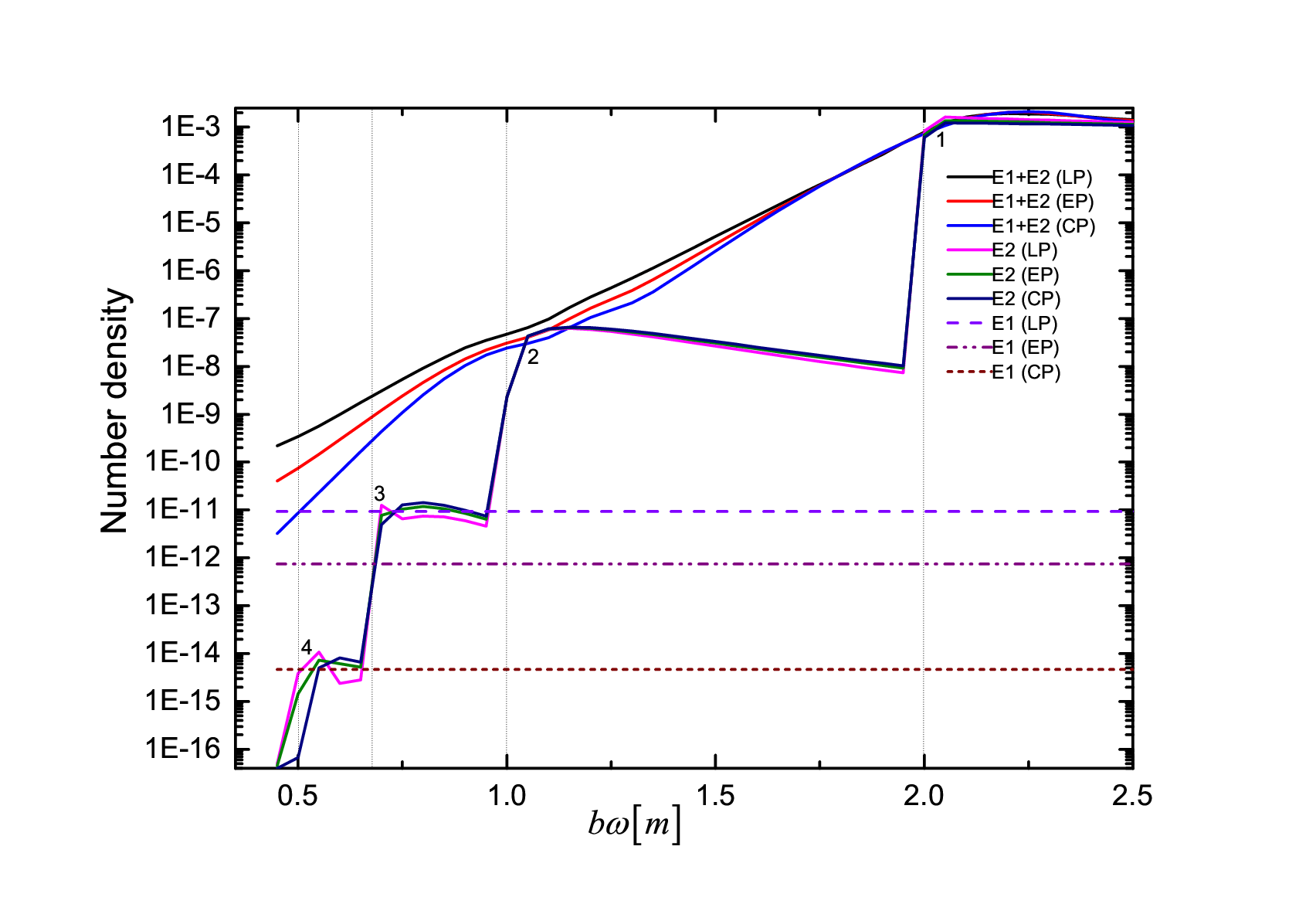}
\caption{Number density of created pairs as a function of the harmonic frequency $b\omega$ for $\delta=0$ (LP), $\delta=0.5$ (EP), and $\delta=1$ (CP), for the combined two-color field ($E_1+E_2$), the weak field alone ($E_2$), and the strong field alone ($E_1$). The field parameters are $E_{1s}=0.1\sqrt{2}\,E_{\text{cr}}$, $E_0 = 0.01\sqrt{2}\,E_{\text{cr}}$, $\omega = 0.05\,m$, and $\tau = 100\,m^{-1}$. The steps labeled 4, 3, and 2 mark the four-, three- and two-photon thresholds of the weak field, and the jump labeled 1 at $b\omega = 2m$ marks its one-photon threshold. The $E_2$, $E_1$, and $E_1+E_2$ curves are adapted from Ref.~\cite{Olugh2020}, published open access under the CC BY 4.0 license; the $E_2$ points in the range $b=9$--$20$ are consistent with the single-field calculations reported in the present work.}
\label{fig:number_density}
\end{figure}

This is precisely what is observed: the contraction of the spectra toward the origin at $b=10$ and $b=20$ for linear polarization (Fig.~\ref{fig:delta0}), and, most strikingly, at $b=20$ in circular polarization (Fig.~\ref{fig:delta1}) the closure of the two-photon channel and the collapse of its signal onto the central remnant, while the three-photon ring is expelled to $p_3 \approx 1.1\,m$. Since the residual near-threshold yield is sustained only by the finite pulse bandwidth, a channel sitting at its closure edge is extremely fragile against parameter changes, which explains the about three orders of magnitude drop of the $b=10$ yield from linear to circular polarization. By contrast, the two-photon remnant at $b=20$, though sitting equally at its closure edge, weakens only by about a factor of two from linear to circular polarization (Fig.~\ref{fig:delta1}), mirroring the weak polarization dependence of the number densities near $b\omega = 1\,m$ in Fig.~\ref{fig:number_density}. The momentum spectra at channel-closing edges are therefore among the most sensitive observable signatures of the channel-closing kinematics and the finite pulse bandwidth, with the effective-mass dressing entering only as a small correction \cite{Kohlfurst2014}. Combined with the momentum dependence of the effective energy and the finite pulse bandwidth \cite{Blinne2016, Li2015}, this also accounts for the fine structure near the two-photon threshold.

The central remnant exposed at the two-photon threshold contains a distinct inner sub-ring, which in the single weak field appears in isolation. The additional resonant peak reported for the two-color field in Ref.~\cite{Olugh2020}---there the $20$th peak, located at negative $q_y$ where the strong-field-sustained outer ring overlaps the inner sub-ring---is therefore not an intrinsic single-field feature at threshold; it requires the outer ring to be reopened and sustained by the strong low-frequency field. The inner sub-ring itself, however, is inherited from the weak field, as the present calculation demonstrates.

To disentangle the roles of the two components, we combine the present single-field results with those of Ref.~\cite{Olugh2020} for the strong field alone and the two-color field. The weak high-frequency field carries the intrinsic multiphoton channel structure: it determines which channels are open, and hence the ring radii through Eq.~\eqref{eq:pn}, the step-like threshold behavior of the yield, and the inner sub-ring at the two-photon threshold. When combined with the strong low-frequency field, it also sets the harmonic order that defines the beat-frequency modulation of the total field amplitude. The strong low-frequency field modulates and redistributes this channel structure: it amplifies the yield by shifting the zeros of the quasi-energy $\Omega(t, \mathbf{p})$ closer to the real time axis \cite{Otto2015}, it sets the large momentum scale of the two-color spectrum through its vector potential, it provides the time-to-momentum resolution responsible for resolving the $b-1$ sub-peaks (Sec.~\ref{sec:smooth}), and at the two-photon threshold it sustains the outer ring, whose overlap with the inherited inner sub-ring produces the additional resonant peak \cite{Olugh2020}.

The number densities in Fig.~\ref{fig:number_density} confirm and quantify this picture. For the weak field alone ($E_2$) the density increases with $b\omega$ and exhibits step-like jumps of two to three orders of magnitude at the four-, three- and two-photon thresholds ($b\omega = 0.5$, $0.667$ and $1.0\,m$), in one-to-one correspondence with the threshold structures of the momentum spectra. For the two-color field ($E_1+E_2$) the density closely follows the weak-field curve below $b\omega = 2m$, exceeding it only moderately; at $b\omega = 2m$, where the one-photon channel of the weak field opens, the two-color density jumps by about five orders of magnitude, while the weak field alone remains near the $10^{-8}$ level.

The polarization curves make the same point: the strong field alone ($E_1$, horizontal lines) is strongly polarization dependent, its density dropping by about four orders of magnitude from linear to circular polarization---the hallmark of the tunneling regime---whereas the weak-field and two-color curves for LP, EP and CP nearly coincide in the multiphoton regime above the thresholds. In the multiphoton-dominated regime the polarization signature is thus governed by the weak-field component, the opposite of the tunneling regime, in full agreement with the trend reported in Ref.~\cite{Olugh2020}.

\section{Conclusion}\label{sec:conclusion}
We have computed, with the DHW formalism, the momentum spectra of pairs created by a single elliptically polarized weak field, for five polarizations from linear to circular and for frequency ratios covering the five- to two-photon regimes.

Rings and arcs dominate the spectra. Their radii are fixed by the dominant open channel, Eq.~\eqref{eq:pn}, and barely move with the ellipticity. The ellipticity instead acts in two ways: it redirects the intensity along the ring, from the $\pm q_x$ direction toward $\pm q_y$, and it reshapes the low-momentum threshold structures, which pass from two longitudinal peaks to a three-part pattern and end as an annular remnant. The yield rises in steps of two to three orders of magnitude at the four-, three- and two-photon thresholds ($b \approx 10, 13.3, 20$). Away from channel-closing edges it changes only by factors of a few between linear and circular polarization---the opposite of the tunneling regime, where it drops by four orders---while the four-photon channel at $b=10$, which sits exactly at its closure edge, alone loses about three orders of magnitude.

Two features of the single-field spectra bear directly on the two-color problem. First, the rings are smooth: the $b-1$ sub-peaks first reported in the two-color spectra of Ref.~\cite{Olugh2020} are absent in the single weak field, because the weak-field vector potential is too small to map different production times onto separable momenta, and because in circular polarization the single-field magnitude carries no sub-cycle timing structure at all; resolving those peaks requires both the beat modulation of the combined field and the large vector potential of the strong component. Second, at the two-photon threshold in circular polarization the closed two-photon channel leaves behind a central remnant with a bare inner sub-ring. The two-color calculation shows that this remnant is inherited from the weak field while the outer ring is reopened and sustained by the strong field, and that their overlap produces the additional resonant peak; once the one-photon channel opens at $b\omega = 2m$, the two-color yield jumps by about five orders of magnitude.

These spectra provide a field-by-field baseline for polarization effects in the multiphoton regime and a clean separation of the roles of the two fields in two-color pair production. A natural next step is to vary the pulse duration, which controls both the bandwidth that sustains channels at their closure edges and the visibility of the sub-cycle structure, and to confront the spectra with analytical models quantitatively.

\begin{acknowledgements}
We thank M. Ababekri for his critical reading of the manuscript and fruitful discussions. During the preparation of this work, the author used AI tools only for language polishing. All derivations, calculations and physical conclusions are independently obtained and verified by the author. This work was supported by the Natural Science Foundation of the Xinjiang Uygur Autonomous Region, PR China, under Grant No. 2024D01A54.
\end{acknowledgements}

\noindent\textbf{Funding} Obulkasim Olugh acknowledges support from the Natural Science Foundation of the Xinjiang Uygur Autonomous Region, PR China, under Grant No. 2024D01A54.

\noindent\textbf{Data Availability Statement} This is a theoretical paper; no datasets were generated or analyzed. All relevant data are provided in the manuscript.

\noindent\textbf{Competing interests} The author declares that he has no competing interests.

\end{document}